\documentclass[10pt,a4paper]{article}

\usepackage[T1]{fontenc}
\usepackage[utf8]{inputenc}
\usepackage[english]{babel}
\usepackage{lmodern}
\usepackage[margin=1in]{geometry}
\usepackage{amsmath,amssymb,amsthm,mathtools}
\usepackage{booktabs,threeparttable}
\usepackage{graphicx}
\usepackage{enumitem}
\usepackage[hidelinks]{hyperref}
\usepackage{microtype}
\usepackage{indentfirst}
\usepackage{setspace}
\renewenvironment{abstract}
  {\par\smallskip
   \begin{center}
   \normalfont\bfseries\abstractname
   \end{center}
   \noindent\ignorespaces}
  {\par\medskip}

\theoremstyle{definition}
\newtheorem{assumption}{Assumption}
\newtheorem{proposition}{Proposition}
\newtheorem{corollary}[proposition]{Corollary}

\newcommand{\Qbar}{\overline{Q}}
\newcommand{\Deltapi}{\Delta\pi}
\newcommand{\regU}{\mathrm{U}}
\newcommand{\regD}{\mathrm{D}}

\title{Transaction Fragmentation and Pricing-Regime Choice\\
in Cocoa Procurement:\\
A Theoretical Analysis of Processing-Time Constraints}

\author{
  Haruka Nagamori \\ 
  Graduate School of Humanities and Social Sciences, \\ 
  Chukyo University
  \and 
  Kazuhiko Nishimura \\ 
  Institute of Economics, \\ 
  Chukyo University
}

\date{December 10, 2026}

\begin{document}
\maketitle

\begin{abstract}
\noindent
Motivated by field observations of wet cocoa procurement
in Uganda, this paper examines how transaction fragmentation
affects a buyer's choice between uniform and
quality-differentiated procurement pricing.
The model compares two given price schedules under
processing-time and quantity constraints.
Although differentiated pricing reduces procurement
expenditure per unit, its additional processing
requirements can reduce procurement capacity and
generate an opportunity cost.

Holding total potential supply and realized quality
composition constant, the continuous approximation
establishes that the profit advantage of differentiated
pricing per unit procured under uniform pricing is
non-increasing in transaction fragmentation.
Under additional conditions, a unique regime-switching
threshold exists.
Uniform pricing can be strictly preferred even in the
absence of additional fixed monetary costs.
When transactions are indivisible, however, the profit
ranking can reverse more than once.

These results identify transaction structure and
processing capacity as potential determinants of
procurement pricing regimes.
Even when quality differences are identifiable,
a change in the size and number of incoming transaction
units can alter the buyer's preferred pricing regime
without changing total potential supply.
The field observations motivate this mechanism,
which remains to be tested empirically.
\end{abstract}


\medskip


\newpage
% ============================================================
% 1. INTRODUCTION
% ============================================================
\section{Introduction}
\label{sec:introduction}

Quality-based pricing can provide farmers with incentives
to improve product quality. Nevertheless, agricultural buyers
do not always differentiate procurement prices according
to quality. Field observations of wet cocoa procurement
in Uganda revealed that, after visibly unacceptable beans
and foreign material were removed, accepted beans were
purchased at a uniform unit price. Following fermentation
and drying, the beans were classified into different
quality grades and sold to different downstream markets.
This observation raises the question of why identifiable
quality differences are not necessarily reflected in
procurement prices. To explore one possible explanation,
this study examines how transaction fragmentation affects
a buyer's choice between uniform and quality-differentiated
procurement pricing under processing-time constraints.

Existing studies emphasize several factors affecting
quality differentiation in agricultural markets.
Barzel (1982) \cite{Barzel1982} examines the role of
measurement costs in market organization.
Ayvaz-{\c{C}}avdaro{\u{g}}lu et al. (2021)
\cite{Ayvaz2021} analyze quality-based payments and
farmers' investment incentives, while Mitchell (2022)
\cite{Mitchell2022} examines quality observability,
moral hazard, and quality maintenance along supply chains.
Do Nascimento Miguel (2024) \cite{Miguel2024} provides
empirical evidence that returns to quality in Ethiopian
wheat markets differ according to the observability
of quality attributes.
Closely related to this study, Abate et al. (2026)
\cite{Abate2026} examine agricultural traders' decisions
to segregate certified and uncertified products,
emphasizing fixed separation costs, product availability,
and market size. The present study instead examines how
the operational requirements of quality-differentiated
procurement pricing can reduce the total quantity
procured within a given effective time budget.

The analysis also draws on the operations management
literature on batch processing and setup times
\cite{CachonTerwiesch2013,Feng2021}.
In these frameworks, processing capacity depends on
the amount processed in each batch and the time
required to prepare and process it.
The present study applies this relationship to
agricultural procurement, where incoming bags constitute
transaction units and quality-differentiated payments
may require additional effective processing time.

The model considers a profit-maximizing buyer who
chooses between two given price schedules:
uniform pricing (Regime U) and quality-differentiated
pricing (Regime D). Under differentiated pricing,
the price of higher-quality beans remains unchanged,
while lower-quality beans are purchased at a discount.
Seller participation, potential supply, and arrival
order are held constant.
Differentiated pricing reduces procurement expenditure
per unit under the maintained quality-composition
assumption, but requires additional effective processing
time and may involve fixed monetary implementation costs.
When the available processing time is insufficient
to accommodate the additional procedures, the buyer
may procure a smaller quantity.
Transaction fragmentation is defined as the number
of transaction units relative to potential supply.
Holding total potential supply constant, the model
examines how smaller incoming transaction units
affect the relative procurement capacity and
profitability of the two pricing regimes.

The main result establishes that, under a continuous
approximation and the maintained parameter restrictions,
the profit advantage of differentiated pricing per unit
procured under uniform pricing is non-increasing
in transaction fragmentation.
Thus, once uniform pricing becomes strictly preferred,
differentiated pricing cannot regain strict preference
as fragmentation increases. This result is consistent
with the single-crossing framework of monotone
comparative statics \cite{MilgromShannon1994}.
Under additional conditions, a unique regime-switching
threshold exists. The analysis also shows that uniform
pricing can be strictly preferred even in the absence
of additional fixed monetary costs.
However, when transactions are indivisible, integer
restrictions can generate multiple reversals in
the profit ranking.
The contribution of this study is to identify transaction
fragmentation as a potential determinant of
pricing-regime choice in agricultural procurement.
By combining measurement-cost considerations with
standard batch-processing capacity relationships,
the model demonstrates how the organization of
incoming transactions can affect the profitability
of alternative pricing regimes.

In particular, the analysis distinguishes the ability
to identify quality differences from the profitability
of incorporating those differences into procurement
payments.
Even when total potential supply and realized quality
composition remain unchanged, transaction fragmentation
can alter relative procurement capacity and thereby
change the buyer's preferred pricing regime.
Moreover, the opportunity cost of forgone procurement
can make uniform pricing strictly preferable without
additional fixed monetary implementation costs.

The analysis isolates this operational mechanism
through a comparison of two given price schedules.
% ============================================================
% 2. THE MODEL
% ============================================================
\section{The Model}\label{sec:model}

\subsection{Quality and Pricing Regimes}
\label{subsec:quality}

Consider a cocoa buyer who purchases beans from sellers
arriving sequentially at a procurement site. The buyer can
distinguish two quality types, $i\in\{H,L\}$, where $H$ and
$L$ represent higher- and lower-quality beans, respectively.
Both types satisfy the minimum acceptance standards.
Beans that fail to meet these standards are excluded
from the analysis.
Quality differences are assumed to be visually identifiable
at the time of purchase and contractible once quality-specific
quantities have been established.
However, identifying quality differences does not imply
that the quantities of each quality type can be determined
without additional processing. As discussed by Barzel (1982)
\cite{Barzel1982}, measuring and verifying product attributes
can require economic resources. Implementing quality-dependent
payments may therefore require additional operational
procedures, such as separate weighing and recording,
even when quality differences are visually identifiable.

The buyer chooses between two given pricing regimes:

\begin{itemize}
    \item Uniform pricing ($\regU$): a common unit price
    is paid for both quality types,
    \[
        p_{\regU}=p.
    \]

    \item Quality-differentiated pricing ($\regD$):
    the price of higher-quality beans remains unchanged,
    while lower-quality beans are purchased at a discount,
    \[
        p_H=p,\qquad p_L=p-d.
    \]
\end{itemize}

The price parameters are exogenously given and satisfy
\[
    p>0,\qquad 0<d\leq p.
\]
Here, $d\equiv p_H-p_L$ denotes the difference between
the two quality-specific procurement prices.

\begin{assumption}[Fixed seller participation and supply]
\label{as:participation}
Sellers accept both price schedules. Their planned supply
quantities, quality provision, and arrival order are
independent of the pricing regime.
Strategic manipulation and quality misclassification
are excluded.
\end{assumption}

\begin{assumption}[Procurement scope]
\label{as:scope}
Under both regimes, the buyer accepts both quality types
in their common arrival order, subject to the operational
constraints introduced below.
The analysis is conditional on procuring both acceptable
quality types and does not consider selective procurement
or specialization in a single quality type.
\end{assumption}

These assumptions isolate the operational consequences
of pricing-regime choice from endogenous price setting
and seller responses.
The differentiated price schedule considered here reduces
the procurement payment for lower-quality beans by $d$
per unit while maintaining the price of higher-quality
beans. It represents a particular form of quality-differentiated
pricing rather than the full set of possible quality-dependent
price schedules.
The price parameters and seller acceptance are modeling
assumptions, not empirical findings about the Ugandan
cocoa market.

% ------------------------------------------------------------
% 2.2 Processing Technology and Capacity Constraints
% ------------------------------------------------------------

\subsection{Processing Technology and Capacity Constraints}
\label{subsec:processing}

Suppose that $B\geq1$ transaction units arrive sequentially.
A transaction unit represents an operational unit,
such as a bag, rather than necessarily an individual seller.
In the observed procurement setting, bags were opened,
inspected, weighed, and recorded individually.
Let $q_k>0$ denote the acceptable quantity of cocoa
contained in transaction unit $k$. The total potential
supply of acceptable beans is
\[
    Q=\sum_{k=1}^{B}q_k.
\]
Define transaction fragmentation as
\begin{equation}
    \phi\equiv\frac{B}{Q}.
    \label{eq:fragmentation}
\end{equation}
The average quantity per transaction unit is
$\bar q=1/\phi$. Holding total potential supply fixed,
a higher $\phi$ represents a greater number of smaller
transaction units on average.

Transaction units are processed in their common arrival
order without skipping or partial processing.
Define the cumulative quantity of the first $b$
transaction units as
\[
    W(b)=\sum_{k=1}^{b}q_k,
    \qquad W(0)=0.
\]
Let $H_s(b)$ denote the effective processing time required
to complete these units under regime
$s\in\{\regU,\regD\}$.

Under uniform pricing,
\begin{equation}
    H_{\regU}(b)=G(b;q_1,\ldots,q_b),
\end{equation}
where $G(0)=0$ and $G$ is non-decreasing in $b$.
This function captures the effective time required
for procedures common to both regimes, including
quality inspection, weighing, recording, and payment.

Under differentiated pricing,
\begin{equation}
    H_{\regD}(b)
    =
    H_{\regU}(b)+\sum_{k=1}^{b}\tau_k,
\end{equation}
where $\tau_k\geq0$ denotes the net additional effective
processing time associated with transaction unit $k$.

In the observed procurement setting, beans were visually
inspected, unacceptable beans were removed, and the
remaining beans were weighed at a uniform unit price.
Applying different prices to acceptable quality types
may require additional procedures, such as separating
beans by quality, weighing each quality group separately,
and recording quality-specific quantities.
These potential requirements are consistent with the
economic significance of measurement and verification
costs discussed by \cite{Barzel1982}.

The parameter $\tau_k$ captures only the net increase
in effective processing time, rather than the sum of
the durations of all additional tasks.
Additional work that can be absorbed through parallel
processing without delaying procurement need not
generate positive $\tau_k$.
This distinction is consistent with the role of setup
times, resource constraints, and bottlenecks in process
capacity analysis
\cite{CachonTerwiesch2013,Feng2021}.
The additional effective processing time associated
with differentiated pricing was not measured in the
field observations.

The buyer operates within a given effective processing
time budget $T>0$, conditional on the available personnel
and organizational arrangements during the procurement
period.
This budget does not necessarily correspond to fixed
business hours. The analysis abstracts from endogenous
adjustments in working hours, staffing, and operational
organization. The existence of a binding time constraint
is a condition of the model rather than an established
empirical finding.
The buyer also faces a common quantity limit $K>0$,
which may reflect storage or downstream processing
capacity.

Define the feasible set under regime $s$ as
\[
    \mathcal{B}_s=
    \left\{
    b\in\{0,\ldots,B\}:
    H_s(b)\leq T,\;
    W(b)\leq K
    \right\}.
\]
The maximum number of transaction units that can be
completed under regime $s$ is
\begin{equation}
    b_s=\max\mathcal{B}_s.
\end{equation}
The corresponding procurement quantity is
\begin{equation}
    Q_s=W(b_s),
    \qquad s\in\{\regU,\regD\}.
\end{equation}

\begin{proposition}[Procurement capacity under alternative pricing regimes]
\label{pr:inclusion}
Under the specified processing technology and
operational constraints,
\[
    b_{\regD}\leq b_{\regU},
    \qquad
    Q_{\regD}\leq Q_{\regU}.
\]
\end{proposition}

\begin{proof}
Since $\tau_k\geq0$ for every transaction unit,
$H_{\regD}(b)\geq H_{\regU}(b)$ for all $b$.
Hence, every feasible number of transactions under
regime $\regD$ is also feasible under regime $\regU$.
It follows that $b_{\regD}\leq b_{\regU}$.
Since $W(b)$ is strictly increasing in $b$,
we obtain
\[
    Q_{\regD}=W(b_{\regD})
    \leq W(b_{\regU})=Q_{\regU}.
\]
\end{proof}

Since differentiated pricing requires weakly more
effective processing time, it cannot increase procurement
capacity under the maintained assumptions.
However, positive additional processing time does not
necessarily reduce procurement quantity.
Let $S_{\regU}=T-H_{\regU}(b_{\regU})$ denote the unused
processing time under uniform pricing.

Since the quantity constraint is common across regimes,
for $b_{\regU}\geq1$,
\begin{equation}
    Q_{\regD}<Q_{\regU}
    \iff
    \sum_{k=1}^{b_{\regU}}\tau_k>S_{\regU}.
    \label{eq:quantity-loss}
\end{equation}

To see this, note that $b_{\regU}$ already satisfies
the common quantity constraint $W(b_{\regU})\leq K$.
Hence, $b_{\regU}$ is feasible under regime $\regD$
if and only if
$H_{\regD}(b_{\regU})\leq T$, or equivalently,
$\sum_{k=1}^{b_{\regU}}\tau_k\leq S_{\regU}$.
Since $b_{\regD}\leq b_{\regU}$ and $W(b)$ is strictly
increasing, Equation~\eqref{eq:quantity-loss} follows.

Thus, differentiated pricing reduces procurement quantity
if and only if its additional effective processing
requirements exceed the unused time available under
uniform pricing.
If $b_{\regU}=0$, neither regime procures any
transaction units.

% ------------------------------------------------------------
% 2.3 Profits and Regime Choice
% ------------------------------------------------------------

\subsection{Profits and Regime Choice}
\label{subsec:profits}

Let $\theta\in(0,1)$ denote an exogenously given
share of lower-quality beans.
For each regime with positive procurement quantity,
the realized share of lower-quality beans is assumed
to equal $\theta$.
Unless otherwise stated, $\theta$ is held constant
across regimes and fragmentation levels.
This is a separate assumption from fixed seller participation
and supply. Even with a common arrival order, differences
in procurement quantities may result in different realized
quality compositions.
The common quality composition isolates the operational
effect of transaction fragmentation from changes in the
quality of procured beans. Differences in realized quality
composition are considered in Appendix~\ref{app:quality-composition}.
If a regime procures zero quantity, its quantity-dependent
revenues and procurement payments are zero.

Let $r_H$ and $r_L$ denote expected net revenues per unit
of higher- and lower-quality beans at the time of
procurement, respectively, after accounting for downstream
processing costs but before procurement payments.
We assume that $r_H>r_L$. This assumption is motivated by
field observations of quality-dependent sales after
processing, although the expected net revenues conditional
on quality at procurement were not directly measured.
The expected net revenues do not require a one-to-one
correspondence between quality classifications at
procurement and after processing.

The average expected net revenue per unit is
\begin{equation}
    \bar r=(1-\theta)r_H+\theta r_L.
\end{equation}
Given the exogenous price schedules introduced in
Section~\ref{subsec:quality}, define the unit procurement
margin under uniform pricing as
\begin{equation}
    \mu\equiv\bar r-p>0.
\end{equation}

Under differentiated pricing, the average procurement
payment per unit is
\[
    (1-\theta)p+\theta(p-d)
    =p-\theta d.
\]
Define the unit procurement-cost saving as
\begin{equation}
    a\equiv\theta d>0.
\end{equation}
The unit procurement margin under differentiated pricing
is therefore $\mu+a$.

Let $F\geq0$ denote the additional fixed monetary cost
incurred when differentiated pricing is implemented
during the procurement period.
This cost is independent of the quantity procured and
excludes costs already reflected in unit net revenues
or in the forgone profit arising from reduced procurement
capacity. Common fixed costs are omitted because they
do not affect the comparison between regimes.
The distinction between monetary costs and the opportunity
cost of scarce processing time follows the standard
analysis of bottleneck resources
\cite{CachonTerwiesch2013}.

The buyer's profits under the two regimes are
\begin{equation}
\begin{aligned}
    \pi_{\regU}
    &=\mu Q_{\regU},\\
    \pi_{\regD}
    &=(\mu+a)Q_{\regD}-F.
\end{aligned}
\end{equation}
The profit difference is
\begin{equation}
\label{eq:profit-difference}
\begin{aligned}
    \Deltapi
    &\equiv\pi_{\regD}-\pi_{\regU}\\
    &=aQ_{\regD}-F
    -\mu(Q_{\regU}-Q_{\regD}).
\end{aligned}
\end{equation}

Equation~\eqref{eq:profit-difference} identifies the
central economic trade-off between the two pricing
regimes. Differentiated pricing generates procurement-cost
savings $aQ_{\regD}$ but entails an additional fixed
monetary cost $F$ and a forgone procurement margin
$\mu(Q_{\regU}-Q_{\regD})$.
Related models of agricultural intermediation compare
the expected profits of alternative quality-handling
strategies in the presence of fixed costs
\cite{Abate2026}. The present model focuses on how
additional effective processing time can also reduce
the total quantity procured.

Conditional on choosing between the two specified
pricing regimes, the buyer's choice is characterized by
\begin{equation}
\begin{cases}
    \regD,
    &\text{if }
    aQ_{\regD}>
    F+\mu(Q_{\regU}-Q_{\regD}),\\[4pt]
    \regU,
    &\text{if }
    aQ_{\regD}<
    F+\mu(Q_{\regU}-Q_{\regD}).
\end{cases}
\end{equation}
The buyer is indifferent when the two sides are equal.
Equivalently, differentiated pricing is strictly preferred
if and only if
\begin{equation}
    Q_{\regD}>
    \frac{\mu Q_{\regU}+F}{\mu+a}.
\end{equation}
Even when differentiated pricing increases the profit
margin per unit, uniform pricing may generate higher
total profit if additional processing requirements
sufficiently reduce procurement quantity.

When both regimes procure the same quantity, the
comparison reduces to
\[
    \Deltapi=aQ_{\regU}-F.
\]
Thus, the forgone procurement margin is positive only
when differentiated pricing reduces procurement quantity.

As a limiting case, if $d=0$, then $a=0$.
Holding the processing technology and fixed monetary
cost unchanged, Equation~\eqref{eq:profit-difference}
becomes
\[
    \Deltapi=-F-\mu(Q_{\regU}-Q_{\regD})\leq0.
\]
Uniform pricing is therefore weakly preferred in this
limiting comparison. The subsequent analysis focuses
on the economically nontrivial case in which
differentiated pricing generates positive
procurement-cost savings.
The following section examines how transaction
fragmentation affects this trade-off under a continuous
approximation of the processing technology.

% ============================================================
% 3. THEORETICAL RESULTS
% ============================================================

\section{Theoretical Results}

\subsection{Transaction Fragmentation: A Continuous Approximation}
\label{subsec:approximation}

To examine how transaction fragmentation affects pricing-regime
choice, we introduce a continuous approximation of the discrete
model developed in Section~\ref{sec:model}.
The approximation involves three distinct steps:
specifying a linear processing technology, assuming
equal-sized transaction units, and relaxing the integer
restriction on the number of completed transactions.

\paragraph{Linear processing technology.}

Let $f>0$ denote the fixed effective processing time
per transaction unit under both regimes, $v\geq0$
the processing time per unit of acceptable cocoa,
and $\tau>0$ the net additional effective processing
time per transaction unit under differentiated pricing.
The cumulative processing times are
\begin{equation}
\label{eq:linear-processing}
\begin{aligned}
    H_{\regU}(b)&=fb+vW(b),\\
    H_{\regD}(b)&=(f+\tau)b+vW(b).
\end{aligned}
\end{equation}
Equation~\eqref{eq:linear-processing} follows the standard
distinction between setup time and quantity-dependent
processing time in batch-processing models
\cite{CachonTerwiesch2013,Feng2021}.
The constant $\tau$ isolates additional procedures that
recur at the transaction-unit level, such as separate
weighing and recording, while abstracting from variation
in transaction size, quality composition, and operational
arrangements. These processing relationships are modeling
assumptions rather than estimates from the field observations.

\paragraph{Equal-sized transaction units.}

To isolate fragmentation from heterogeneity in transaction
sizes, assume that
\[
    q_k=\frac{1}{\phi},
    \qquad k=1,\ldots,B.
\]
It follows that
\[
    W(b)=\frac{b}{\phi}.
\]
This assumption is an analytical simplification rather
than a representation of the observed distribution of
bag weights. At this stage, the integer restriction on
transaction units is retained, with $B=Q\phi$.

\paragraph{Continuous relaxation.}

We relax the integer restriction and treat fragmentation
as a positive continuous variable.
Define the maximum quantity available in the absence
of a restrictive time constraint as
\[
    \Qbar\equiv\min\{Q,K\}.
\]
Equation~\eqref{eq:linear-processing} implies effective
processing times per unit of $f\phi+v$ under uniform
pricing and $(f+\tau)\phi+v$ under differentiated pricing.
These expressions correspond to standard batch-processing
capacity relationships: with batch size $m=1/\phi$
and setup time $s$, processing capacity per unit of time is
\[
    \frac{m}{s+vm}
    =
    \frac{1}{s\phi+v}.
\]
See \cite{CachonTerwiesch2013,Feng2021} for related
capacity analysis. Unlike analyses of long-run process
capacity, the present model considers procurement within
a finite effective time budget and a common quantity limit.

The continuous procurement quantities are therefore
\begin{equation}
\label{eq:continuous-quantities}
\begin{aligned}
    Q_{\regU}(\phi)
    &=
    \min\left\{
    \Qbar,\frac{T}{f\phi+v}
    \right\},\\[4pt]
    Q_{\regD}(\phi)
    &=
    \min\left\{
    \Qbar,\frac{T}{(f+\tau)\phi+v}
    \right\}.
\end{aligned}
\end{equation}
Equation~\eqref{eq:continuous-quantities} implies that
both quantities are non-increasing in fragmentation and
\[
    Q_{\regD}(\phi)\leq Q_{\regU}(\phi).
\]
Throughout the fragmentation analysis,
$Q,K,T,f,v,\tau,\mu,a,F$ are held constant.
The continuous domain $\phi>0$ is an analytical
extension: for fixed $Q$, the equal-sized discrete model
admits only $\phi=B/Q$ with positive integer $B$.
An empirically relevant domain may be further restricted
by feasible transaction sizes.
The relationship between the discrete and continuous
models is examined in
Appendix~\ref{app:discrete-continuous}.

\paragraph{Capacity-constraint regions.}

Equation~\eqref{eq:continuous-quantities} defines
three capacity-constraint regions, summarized in
Table~\ref{tab:capacity-regions}.

\begin{table}[htbp]
\centering
\caption{Capacity-constraint regions}
\label{tab:capacity-regions}
\begin{tabular}{clcc}
\toprule
Region & Condition & $Q_{\regU}$ & $Q_{\regD}$ \\
\midrule
I
& $((f+\tau)\phi+v)\Qbar\leq T$
& $\Qbar$
& $\Qbar$ \\[6pt]
II
& $\begin{gathered}
(f\phi+v)\Qbar\leq T\\
<((f+\tau)\phi+v)\Qbar
\end{gathered}$
& $\Qbar$
& $\dfrac{T}{(f+\tau)\phi+v}$ \\[12pt]
III
& $T<(f\phi+v)\Qbar$
& $\dfrac{T}{f\phi+v}$
& $\dfrac{T}{(f+\tau)\phi+v}$ \\
\bottomrule
\end{tabular}
\end{table}

The time budget restricts neither regime in Region I,
only differentiated pricing in Region II,
and both regimes in Region III.
Not all regions necessarily occur within a given
fragmentation domain.

Substituting Equation~\eqref{eq:continuous-quantities}
into Equation~\eqref{eq:profit-difference} yields
\begin{equation}
\label{eq:regional-profit-difference}
\Deltapi(\phi)=
\begin{cases}
a\Qbar-F,
& \text{Region I},\\[6pt]
\dfrac{(\mu+a)T}{(f+\tau)\phi+v}
-\mu\Qbar-F,
& \text{Region II},\\[10pt]
\dfrac{(\mu+a)T}{(f+\tau)\phi+v}
-\dfrac{\mu T}{f\phi+v}-F,
& \text{Region III}.
\end{cases}
\end{equation}
Equation~\eqref{eq:regional-profit-difference} is
constant in Region I and strictly decreasing in Region II.
In the interior of Region III,
\begin{equation}
\label{eq:profit-fragmentation-derivative}
\frac{\partial\Deltapi}{\partial\phi}
=
-\frac{(\mu+a)T(f+\tau)}
{\big((f+\tau)\phi+v\big)^2}
+
\frac{\mu Tf}
{(f\phi+v)^2}.
\end{equation}
The sign of Equation~\eqref{eq:profit-fragmentation-derivative}
is generally ambiguous. Hence, the unnormalized profit
difference need not decrease monotonically with fragmentation.

% ------------------------------------------------------------
% 3.2 Main Proposition
% ------------------------------------------------------------

\subsection{Main Proposition: Monotonicity of Normalized Profit Differences}
\label{subsec:main-result}

Since regime choice depends on the sign rather than
the magnitude of the profit difference, define
\begin{equation}
\label{eq:normalized-profit}
Z(\phi)
\equiv
\frac{\Deltapi(\phi)}{Q_{\regU}(\phi)}.
\end{equation}
Because $Q_{\regU}(\phi)>0$ in the continuous approximation,
Equation~\eqref{eq:normalized-profit} preserves the
profit ranking.

Economically, $Z(\phi)$ measures the incremental profit
from adopting differentiated pricing per unit of
procurement attainable under uniform pricing.
This normalization provides a common benchmark for
comparing the relative profitability of the two regimes
at different levels of transaction fragmentation.
It does not imply that the total profit difference
itself is monotonic.
Define the relative procurement quantity as
\[
R(\phi)
\equiv
\frac{Q_{\regD}(\phi)}{Q_{\regU}(\phi)}.
\]
Using Equation~\eqref{eq:profit-difference},
we obtain
\begin{equation}
\label{eq:normalized-decomposition}
Z(\phi)
=
(\mu+a)R(\phi)
-\mu
-\frac{F}{Q_{\regU}(\phi)}.
\end{equation}

\begin{proposition}[Monotonicity of normalized profit differences]
\label{pr:monotonicity}

Consider the continuous approximation with
\[
Q>0,\quad K>0,\quad T>0,\quad
f>0,\quad v\geq0,\quad \tau>0,
\]
and
\[
\mu>0,\quad a>0,\quad F\geq0.
\]
Holding these parameters constant, both the relative
procurement quantity $R(\phi)$ and the normalized
profit difference $Z(\phi)$ are continuous and
non-increasing in transaction fragmentation $\phi>0$.
Consequently, if uniform pricing is strictly preferred
at some fragmentation level $\phi_1>0$, it remains
strictly preferred at every $\phi_2>\phi_1$.

\end{proposition}

The proof is provided in Appendix~\ref{app:proofs}.

Equation~\eqref{eq:normalized-decomposition} identifies
the two channels underlying
Proposition~\ref{pr:monotonicity}: the non-increasing
relative procurement quantity $R(\phi)$ and the
non-decreasing fixed monetary cost per unit of uniform
procurement, $F/Q_{\regU}(\phi)$.
Ordering differentiated pricing below uniform pricing,
the preservation of strict preference for uniform pricing
is consistent with the single-crossing framework of
monotone comparative statics
\cite{MilgromShannon1994}.
Here, the direction of regime choice is derived from
the specified procurement technology rather than
imposed directly on regime preferences.

Proposition~\ref{pr:monotonicity} does not establish
monotonicity of the unnormalized profit difference,
as indicated by
Equation~\eqref{eq:profit-fragmentation-derivative},
nor does it restrict arbitrary choices at indifference.
The result is conditional on the continuous approximation:
integer restrictions can generate multiple reversals
in the profit ranking, as demonstrated in
Appendix~\ref{app:discrete-continuous}.

% ------------------------------------------------------------
% 3.3 Regime-Switching Threshold
% ------------------------------------------------------------

\subsection{Regime-Switching Threshold}
\label{subsec:threshold}

Proposition~\ref{pr:monotonicity} establishes the
direction of regime choice but does not guarantee
the existence of a switching threshold.

\begin{corollary}[Existence and uniqueness of a regime-switching threshold]
\label{cor:threshold}

Suppose that the conditions of
Proposition~\ref{pr:monotonicity} hold and
\[
F>0,
\qquad
\Deltapi(\phi_0)>0
\]
for some $\phi_0>0$.
If fragmentation varies continuously over the
unbounded domain $\phi>0$, there exists a unique
threshold $\phi^*>\phi_0$ such that
\[
\begin{cases}
\Deltapi(\phi)>0,
& 0<\phi<\phi^*,\\[4pt]
\Deltapi(\phi)=0,
& \phi=\phi^*,\\[4pt]
\Deltapi(\phi)<0,
& \phi>\phi^*.
\end{cases}
\]

\end{corollary}

The proof is provided in Appendix~\ref{app:proofs}.
From Equation~\eqref{eq:regional-profit-difference},
a threshold in Region II is given by
\begin{equation}
\label{eq:switching-threshold}
\phi^*
=
\frac{1}{f+\tau}
\left(
\frac{(\mu+a)T}{\mu\Qbar+F}-v
\right).
\end{equation}
Equation~\eqref{eq:switching-threshold} is valid only
if $\phi^*>0$ and the conditions for Region II in
Table~\ref{tab:capacity-regions} hold.
Otherwise, under the conditions of
Corollary~\ref{cor:threshold}, the threshold lies
in Region III.

\paragraph{Bounded fragmentation domains.}

For $F>0$, a unique interior switching threshold exists
within a closed interval
$[\underline{\phi},\overline{\phi}]$, where
$0<\underline{\phi}<\overline{\phi}$,
if and only if
\[
Z(\underline{\phi})>0,
\qquad
Z(\overline{\phi})<0.
\]
Equality at an endpoint indicates indifference rather
than a strict interior switch.
Thus, Corollary~\ref{cor:threshold} does not guarantee
a threshold within an empirically relevant range.

\paragraph{Zero fixed monetary cost.}

Setting $F=0$ in
Equation~\eqref{eq:normalized-decomposition}
and substituting the quantities in Region III yields
\begin{equation*}
Z(\phi)
=
\frac{av+(af-\mu\tau)\phi}
{(f+\tau)\phi+v}.
\end{equation*}
Consequently,
\[
\lim_{\phi\to\infty}Z(\phi)
=
\frac{af-\mu\tau}{f+\tau}.
\]
Since $Z(\phi)\to a>0$ as $\phi\to0^+$ when $F=0$,
a unique switching threshold exists over the full
continuous domain if and only if
\[
\mu\tau>af.
\]
When $v>0$, a threshold in Region III satisfies
\[
\phi^*
=
\frac{av}{\mu\tau-af},
\]
provided that the conditions for Region III in
Table~\ref{tab:capacity-regions} hold.
Otherwise, the threshold occurs in Region II and
is given by Equation~\eqref{eq:switching-threshold}
with $F=0$.
When $v=0$ and $\mu\tau>af$, the threshold occurs
in Region II.

The remaining cases are summarized as follows:
\begin{itemize}
    \item If $\mu\tau<af$, differentiated pricing
    is strictly preferred throughout the continuous domain.

    \item If $\mu\tau=af$ and $v>0$, differentiated
    pricing is strictly preferred at every finite
    fragmentation level, with $Z(\phi)\to0$ as
    $\phi\to\infty$.

    \item If $\mu\tau=af$ and $v=0$, the regimes
    are indifferent once both are constrained
    by the time budget.
\end{itemize}

For a bounded fragmentation domain, a strict interior
switch requires both positive and negative values of
$Z(\phi)$ within the relevant range.
These results demonstrate that the opportunity cost of
effective processing time alone can outweigh the
procurement-cost savings from differentiated pricing.

% ------------------------------------------------------------
% 3.4 Comparative Statics
% ------------------------------------------------------------

\subsection{Comparative Statics}
\label{subsec:comparative-statics}

We examine the effects of additional effective processing
time, quality composition, and fixed monetary costs,
holding all other underlying parameters constant.
Since $Q_{\regU}$ is unchanged when $\tau$, $\theta$,
or $F$ varies individually,
Equation~\eqref{eq:normalized-profit} implies that
the comparative statics of $\Deltapi$ and $Z$
have the same sign.

\paragraph{Additional effective processing time.}

Differentiating
Equation~\eqref{eq:regional-profit-difference}
with respect to $\tau$ in the interior of Regions II
and III yields
\begin{equation}
\label{eq:comparative-tau}
\frac{\partial\Deltapi}{\partial\tau}
=
-\frac{(\mu+a)T\phi}
{\big((f+\tau)\phi+v\big)^2}
<0.
\end{equation}
In the interior of Region I, the derivative is zero.
Although differentiability is not guaranteed at the
region boundaries, $\Deltapi$ is continuous and
non-increasing in $\tau$.
Equation~\eqref{eq:comparative-tau} captures the
adverse effect of additional processing requirements
on the profitability of differentiated pricing
when its procurement capacity is affected.

\paragraph{Quality composition.}

Let $g\equiv r_H-r_L>0$. Recall that
\[
\mu=r_H-p-g\theta,
\qquad
a=d\theta.
\]
Holding the price parameters, expected quality-specific
net revenues, and processing technology constant,
differentiation of
Equation~\eqref{eq:profit-difference} yields
\begin{equation}
\label{eq:comparative-theta}
\frac{\partial\Deltapi}{\partial\theta}
=
dQ_{\regD}
+
g(Q_{\regU}-Q_{\regD})
\geq0.
\end{equation}
Since $d>0$, $g>0$, and
$0\leq Q_{\regD}\leq Q_{\regU}$,
the inequality is strict whenever $Q_{\regU}>0$.
If $Q_{\regU}=0$, both procurement quantities are zero
and the derivative is zero.

The two terms in Equation~\eqref{eq:comparative-theta}
represent increased procurement-cost savings and a
reduced margin forgone on uncompleted purchases,
respectively.
This result is conditional on common realized quality
composition, unchanged procurement quantities, and
$\mu>0$. In particular, $\tau$ is held constant
when $\theta$ varies.
Differences in realized quality composition across
regimes are examined in Appendix~\ref{app:quality-composition}.

\paragraph{Fixed monetary costs.}

From Equation~\eqref{eq:profit-difference},
\begin{equation}
\label{eq:comparative-F}
\frac{\partial\Deltapi}{\partial F}=-1.
\end{equation}
Equations~\eqref{eq:comparative-tau}--\eqref{eq:comparative-F}
describe changes in relative profitability rather than
guaranteed changes in the preferred pricing regime.
A strict regime switch requires the profit difference
to change sign.

% ============================================================
% 4. DISCUSSION
% ============================================================

\section{Numerical Illustration and Discussion}
\label{sec:numerical}

% ------------------------------------------------------------
% 4.1 Numerical Illustration
% ------------------------------------------------------------

\subsection{Numerical Illustration}
\label{subsec:numerical-illustration}

This subsection illustrates the effects of transaction
fragmentation on procurement quantities, relative profits,
and pricing-regime choice. All parameter values are
hypothetical and are not empirically estimated from
the Ugandan cocoa market.

\paragraph{Parameterization.}

The procurement and processing parameters are
\[
\begin{gathered}
    Q=100,\qquad K=80,\qquad T=100,\\
    f=1,\qquad v=0.2,\qquad \tau=1.
\end{gathered}
\]
The price, quality, and monetary cost parameters are
\[
\begin{gathered}
    p=10,\qquad d=2,\qquad \theta=0.4,\\
    r_H=13,\qquad r_L=10.5,\qquad F=10.
\end{gathered}
\]
These parameters imply $p_{\regU}=p_H=10$ and $p_L=8$,
with
\[
    \bar r=12,\qquad
    \mu=2,\qquad
    a=0.8,\qquad
    \Qbar=80.
\]

\paragraph{Procurement quantities and profits.}

Substituting these parameters into
Equation~\eqref{eq:continuous-quantities} yields
\begin{equation}
\begin{aligned}
    Q_{\regU}(\phi)
    &=
    \min\left\{
    80,\frac{100}{\phi+0.2}
    \right\},\\[4pt]
    Q_{\regD}(\phi)
    &=
    \min\left\{
    80,\frac{100}{2\phi+0.2}
    \right\}.
\end{aligned}
\end{equation}
From Equation~\eqref{eq:profit-difference},
the corresponding profit difference is
\[
    \Deltapi(\phi)
    =
    2.8Q_{\regD}(\phi)
    -2Q_{\regU}(\phi)-10.
\]
Table~\ref{tab:numerical} summarizes the resulting
procurement quantities, profit differences,
and preferred pricing regimes.

\begin{table}[htbp]
\centering
\caption{Numerical illustration of pricing-regime choice}
\label{tab:numerical}
\begin{tabular}{@{}ccccccc@{}}
\toprule
$\phi$
& $Q_{\regU}$
& $Q_{\regD}$
& $\Deltapi$
& $Z(\phi)$
& Region
& Choice \\
\midrule
0.20 & 80.00 & 80.00 & 54.00  &  0.675 & I   & D \\
0.60 & 80.00 & 71.43 & 30.00  &  0.375 & II  & D \\
1.00 & 80.00 & 45.45 & -42.73 & -0.534 & II  & U \\
1.50 & 58.82 & 31.25 & -40.15 & -0.683 & III & U \\
\bottomrule
\end{tabular}

\smallskip
\begin{minipage}{0.95\linewidth}
\footnotesize
\textit{Notes:} All parameter values are hypothetical.
The results are based on the continuous approximation.
Regions I--III correspond to
Table~\ref{tab:capacity-regions}.
D and U denote quality-differentiated and uniform
pricing, respectively. Reported values are rounded.
\end{minipage}
\end{table}

As shown in Table~\ref{tab:numerical},
greater fragmentation can reduce procurement quantities
under differentiated pricing sufficiently to make
uniform pricing more profitable.

\paragraph{Regime-switching threshold.}

Under the specified parameters, Region II is given by
\[
    0.525<\phi\leq1.05.
\]
Applying Equation~\eqref{eq:switching-threshold} yields
\[
    \phi^*
    =
    \frac{1}{2}
    \left(
    \frac{280}{170}-0.2
    \right)
    \approx0.7235.
\]
Since $\phi^*$ lies within Region II,
Corollary~\ref{cor:threshold} characterizes the
corresponding regime choice.

Table~\ref{tab:numerical} also illustrates the distinction
between the unnormalized and normalized profit differences.
Between $\phi=1.00$ and $\phi=1.50$, $\Deltapi$ increases
from $-42.73$ to $-40.15$, whereas $Z(\phi)$ decreases
from $-0.534$ to $-0.683$, consistent with
Proposition~\ref{pr:monotonicity}.

% ------------------------------------------------------------
% 4.2 Economic Interpretation
% ------------------------------------------------------------

\subsection{Economic Interpretation}
\label{subsec:interpretation}

The theoretical results distinguish the observability
of quality from the profitability of applying
quality-differentiated procurement prices.
Even when quality differences are identifiable,
translating these differences into payments may require
additional effective processing time.

Equations~\eqref{eq:quantity-loss}
and~\eqref{eq:profit-difference} identify two distinct
operational situations.
When additional procedures can be accommodated within
existing operational slack, differentiated pricing
does not reduce procurement quantity.
When these procedures exceed the available slack,
however, they generate an opportunity cost through
forgone procurement.
The relative profitability of differentiated pricing
therefore depends not only on procurement-cost savings
but also on the buyer's ability to process incoming
transactions.

An important implication is that the organization of
potential supply can influence pricing-regime choice
even when its total quantity and quality composition
remain unchanged.
A larger number of smaller transaction units increases
the additional processing requirements for completing
a given quantity of procurement under differentiated
pricing.
When processing capacity is constrained, the resulting
opportunity cost can outweigh procurement-cost savings
and make uniform pricing strictly preferable.

The analysis also highlights the economic role of
processing technology.
As shown in Equation~\eqref{eq:comparative-tau},
a reduction in additional effective processing time
improves the relative profitability of differentiated
pricing when its procurement capacity is affected.
Organizational or technological improvements may
therefore change the buyer's preferred pricing regime
without changing product quality or the specified
price schedules, provided that the profit difference
changes sign.

In the observed Ugandan cocoa procurement setting,
bags were opened and beans were inspected before
weighing.
Visibly unacceptable beans and foreign material were
removed, while accepted beans were purchased at a
common unit price.
Procurement continued after sunset, and the observed
session ended following an instruction from the
supervisor rather than an observed exhaustion of
the available processing time.
Some sellers waited while procurement procedures
were completed.
Although these observations motivate the proposed
mechanism, neither the additional effective processing
time associated with differentiated pricing nor the
resulting forgone procurement was directly measured.

% ============================================================
% 5. CONCLUSION
% ============================================================
\section{Conclusion}
\label{sec:conclusion}

Motivated by field observations of wet cocoa procurement
in Uganda, this paper examines how transaction
fragmentation affects pricing-regime choice under
processing-time constraints.
The model identifies a trade-off between the
procurement-cost savings associated with differentiated
pricing and the opportunity cost of forgone procurement
arising from its additional processing requirements.

Under the continuous approximation,
Proposition~\ref{pr:monotonicity} establishes that the
normalized profit difference is non-increasing in
transaction fragmentation.
Corollary~\ref{cor:threshold} identifies the conditions
under which a unique regime-switching threshold exists.
The analysis further demonstrates that uniform pricing
can be strictly preferred even in the absence of
additional fixed monetary costs.
For indivisible transactions, however, the profit
ranking can reverse more than once, as demonstrated in
Appendix~\ref{app:discrete-continuous}.

The central economic implication is that procurement
pricing regimes can depend on the structure of
incoming transactions as well as on product quality.
Even when total potential supply and realized quality
composition remain unchanged, transaction fragmentation
can alter relative procurement capacity and thereby
affect the buyer's preferred pricing regime.
Processing technology is also relevant because
reductions in additional processing requirements can
improve the relative profitability of differentiated
pricing.
By applying measurement-cost considerations and
batch-processing capacity relationships to agricultural
procurement, this study identifies an operational
mechanism through which uniform pricing can arise
despite identifiable quality differences.

The results are derived under specified price schedules,
fixed seller participation and supply, a given arrival
order, common realized quality composition, and
operational constraints.
Future empirical research could test the proposed
mechanism by measuring additional processing
requirements and their effects on procurement quantities.
Further theoretical extensions could incorporate
endogenous pricing and seller responses and examine
the welfare implications of alternative pricing regimes.

\section*{Acknowledgements}

The author would like to thank Professor Kazuhiko
Nishimura for his valuable advice and comments
during the development of this research.
Any remaining errors are the sole responsibility
of the author.

% ============================================================
% APPENDIX
% ============================================================

\appendix

\section{Mathematical Proofs}
\label{app:proofs}

% ------------------------------------------------------------
% A.1 Monotonicity
% ------------------------------------------------------------

\subsection{Monotonicity of Normalized Profit Differences}

\begin{proof}[Proof of Proposition~\ref{pr:monotonicity}]

Recall that
\[
Z(\phi)
=(\mu+a)R(\phi)
-\mu
-\frac{F}{Q_{\regU}(\phi)},
\qquad
R(\phi)=\frac{Q_{\regD}(\phi)}{Q_{\regU}(\phi)}.
\]

Using the capacity-constraint regions defined in
Section~\ref{subsec:approximation}, the relative
procurement quantity is

\[
R(\phi)=
\begin{cases}
1,
& \text{Region I},\\[6pt]
\dfrac{T}{\Qbar((f+\tau)\phi+v)},
& \text{Region II},\\[10pt]
\dfrac{f\phi+v}{(f+\tau)\phi+v},
& \text{Region III}.
\end{cases}
\]

Differentiating within the interior of each region gives

\[
R'(\phi)=
\begin{cases}
0,
& \text{Region I},\\[6pt]
-\dfrac{T(f+\tau)}
{\Qbar((f+\tau)\phi+v)^2},
& \text{Region II},\\[10pt]
-\dfrac{\tau v}
{((f+\tau)\phi+v)^2},
& \text{Region III}.
\end{cases}
\]

Under the maintained parameter restrictions,
$R'(\phi)\leq0$ in every region.

In particular, when $v=0$, the relative procurement
quantity in Region III is constant and equals
$f/(f+\tau)$.

Both procurement quantity functions in
Equation~\eqref{eq:continuous-quantities} are continuous,
including at the region boundaries.
Since $Q_{\regU}(\phi)>0$, their ratio $R(\phi)$ is
continuous and globally non-increasing.

Furthermore,

\[
Q_{\regU}(\phi)
=\min\left\{
\Qbar,\frac{T}{f\phi+v}
\right\}
\]

is positive, continuous, and non-increasing.
Since $F\geq0$, the term $-F/Q_{\regU}(\phi)$
is continuous and non-increasing.
Given $\mu+a>0$, it follows that $Z(\phi)$ is
continuous and non-increasing.

Finally, since

\[
\operatorname{sgn}Z(\phi)
=\operatorname{sgn}\Deltapi(\phi),
\]

if $\Deltapi(\phi_1)<0$, then for every $\phi_2>\phi_1$,

\[
Z(\phi_2)\leq Z(\phi_1)<0.
\]

Consequently, $\Deltapi(\phi_2)<0$,
establishing the result.

\end{proof}

% ------------------------------------------------------------
% A.2 Regime-switching threshold
% ------------------------------------------------------------

\subsection{Existence and Uniqueness of the Switching Threshold}

\begin{proof}[Proof of Corollary~\ref{cor:threshold}]

Suppose that $F>0$ and $\Deltapi(\phi_0)>0$
for some $\phi_0>0$, and consider the unbounded
continuous domain $\phi>0$.

Since $f>0$ and $\tau>0$,

\[
\lim_{\phi\to\infty}Q_{\regU}(\phi)
=
\lim_{\phi\to\infty}Q_{\regD}(\phi)
=0.
\]

It follows that

\[
\lim_{\phi\to\infty}\Deltapi(\phi)
=-F<0.
\]

By continuity and the intermediate value theorem,
there exists at least one $\phi^*>\phi_0$
satisfying $\Deltapi(\phi^*)=0$.

To establish uniqueness, recall that $Z(\phi)$
is non-increasing and has the same sign as
$\Deltapi(\phi)$.

In Region I,

\[
Z(\phi)=a-\frac{F}{\Qbar}.
\]

If Region I is nonempty, this constant must be
positive because $Z(\phi_0)>0$ and $Z(\phi)$
is non-increasing.

In the interiors of Regions II and III,

\[
Z'(\phi)=
\begin{cases}
-\dfrac{(\mu+a)T(f+\tau)}
{\Qbar((f+\tau)\phi+v)^2},
& \text{Region II},\\[12pt]
-\dfrac{(\mu+a)\tau v}
{((f+\tau)\phi+v)^2}
-\dfrac{Ff}{T},
& \text{Region III}.
\end{cases}
\]

Given $F>0$, both expressions are strictly negative.

In particular, even when $v=0$, the derivative
in Region III remains strictly negative because

\[
Z'(\phi)=-\frac{Ff}{T}<0.
\]

Thus, $Z(\phi)$ is strictly decreasing outside
Region I and continuous across region boundaries.
Since it is positive in Region I whenever that
region exists, it can have only one zero.

Combining existence and uniqueness with the
non-increasing property of $Z(\phi)$ and the
sign equivalence between $Z(\phi)$ and
$\Deltapi(\phi)$ yields

\[
\begin{cases}
\Deltapi(\phi)>0,
& 0<\phi<\phi^*,\\[4pt]
\Deltapi(\phi)=0,
& \phi=\phi^*,\\[4pt]
\Deltapi(\phi)<0,
& \phi>\phi^*.
\end{cases}
\]

\end{proof}

% ============================================================
% APPENDIX B
% ============================================================
\section{Approximation and Robustness}
\label{app:robustness}

This appendix examines the relationship between the
discrete and continuous models and the robustness
of the baseline regime comparison.

% ------------------------------------------------------------
% B.1 Discrete and continuous procurement
% ------------------------------------------------------------

\subsection{Discrete and Continuous Procurement}
\label{app:discrete-continuous}

Consider the equal-sized discrete model described in
Section~\ref{subsec:approximation}. Let

\[
m=\frac{1}{\phi},
\qquad
s_{\regU}=f,
\qquad
s_{\regD}=f+\tau,
\]

where $m$ is the common transaction size and
$s_j$ is the fixed effective processing time per
transaction under regime $j\in\{\regU,\regD\}$.

For an integer number of transaction units
$B=Q\phi$, the discrete procurement quantity is

\[
Q_j^{\mathrm{disc}}
=
m\left\lfloor
\min\left\{
B,\frac{K}{m},
\frac{T}{s_j+vm}
\right\}
\right\rfloor.
\]

Relaxing the integer restriction gives the continuous
procurement quantity

\[
Q_j^{\mathrm{cont}}
=
\min\left\{
\Qbar,\frac{T}{s_j\phi+v}
\right\},
\]

which corresponds to
Equation~\eqref{eq:continuous-quantities}.

Define the quantity approximation error as

\[
e_j
=
Q_j^{\mathrm{cont}}
-
Q_j^{\mathrm{disc}}.
\]

By the defining property of the floor function,

\[
0\leq e_j<m=\frac{1}{\phi}.
\]

Holding the common realized quality composition
and all other parameters constant, the difference
between the continuous and discrete profit differences is

\[
\Deltapi^{\mathrm{cont}}
-
\Deltapi^{\mathrm{disc}}
=
(\mu+a)e_{\regD}
-
\mu e_{\regU}.
\]

Since $\mu>0$, $a>0$, and $0\leq e_j<m$,

\[
-\mu m
<
\Deltapi^{\mathrm{cont}}
-
\Deltapi^{\mathrm{disc}}
<
(\mu+a)m.
\]

Consequently,

\[
\left|
\Deltapi^{\mathrm{cont}}
-
\Deltapi^{\mathrm{disc}}
\right|
<
\frac{\mu+a}{\phi}.
\]

A sufficient condition for the two models to yield
the same strict profit ranking is therefore

\[
\boxed{
\left|\Deltapi^{\mathrm{cont}}\right|
\geq
\frac{\mu+a}{\phi}.
}
\]

This condition provides a pointwise guarantee at
a given fragmentation level under equal-sized
transaction units. It does not establish robustness
to heterogeneous transaction sizes, differences
in realized quality composition, or changes in
arrival order. Nor does it establish global
monotonicity of the profit ranking in the discrete
model.

\paragraph{A discrete counterexample.}

Even with equal-sized transaction units, integer
restrictions can generate multiple reversals in the
profit ranking.

Consider the following hypothetical parameters:

\[
Q=K=12,\qquad T=6,
\]

\[
f=\tau=v=\mu=1,\qquad
a=0.7,\qquad F=0.1.
\]

Holding all exogenous parameters other than the
number of transaction units $B$ constant, the discrete
model yields the results in
Table~\ref{tab:discrete-counterexample}.

\begin{table}[htbp]
\centering
\caption{Profit-ranking reversals in the discrete model}
\label{tab:discrete-counterexample}
\begin{tabular}{cccccc}
\toprule
$B$ & $\phi$ & $m$
& $Q_{\regU}^{\mathrm{disc}}$
& $Q_{\regD}^{\mathrm{disc}}$
& $\Deltapi^{\mathrm{disc}}$ \\
\midrule
4  & $1/3$ & 3 & 3 & 3 &  2.0 \\
6  & $1/2$ & 2 & 4 & 2 & -0.7 \\
12 & $1$   & 1 & 3 & 2 &  0.3 \\
\bottomrule
\end{tabular}
\end{table}

As fragmentation increases, the strictly preferred
regime changes from $\regD$ to $\regU$ and then
back to $\regD$.

These reversals arise from the integer restriction
on the number of completed transactions, even
though transaction sizes are homogeneous at each
fragmentation level and realized quality composition
is held constant.

The example does not contradict
Proposition~\ref{pr:monotonicity}, which applies
to the continuous approximation. Rather, it
demonstrates why its monotonicity result cannot
be extended directly to the discrete model.

% ------------------------------------------------------------
% B.2 Differences in quality composition
% ------------------------------------------------------------

\subsection{Differences in Quality Composition}
\label{app:quality-composition}

Let $\theta_{\regU}$ and $\theta_{\regD}$ denote
the realized shares of lower-quality beans under
uniform and differentiated pricing, respectively.
Consider a given fragmentation level with positive
procurement quantities, holding procurement quantities
and processing technology fixed.

Define

\[
g=r_H-r_L>0,
\qquad
d=p_H-p_L>0,
\]

where $p_H=p$ and $p_L=p-d$ under differentiated
pricing.

The unit procurement margin under uniform pricing is

\[
\mu_{\regU}
=
r_H-p-g\theta_{\regU},
\]

while the corresponding margin under differentiated
pricing is

\[
r_H-p+(d-g)\theta_{\regD}.
\]

The profit difference can therefore be expressed as

\[
\begin{aligned}
\Deltapi
={}&d\theta_{\regU}Q_{\regD}
-F\\
&-\mu_{\regU}(Q_{\regU}-Q_{\regD})\\
&+(d-g)(\theta_{\regD}-\theta_{\regU})
Q_{\regD}.
\end{aligned}
\]

Let $\Deltapi_0$ denote the baseline profit difference
evaluated at the common realized quality share
$\theta_{\regU}$, with the same procurement quantities:

\[
\Deltapi_0
=
d\theta_{\regU}Q_{\regD}
-F
-\mu_{\regU}(Q_{\regU}-Q_{\regD}).
\]

It follows that

\[
\Deltapi-\Deltapi_0
=
(d-g)(\theta_{\regD}-\theta_{\regU})Q_{\regD}.
\]

If $|\theta_{\regD}-\theta_{\regU}|\leq\varepsilon$
for some $\varepsilon\geq0$, then

\[
|\Deltapi-\Deltapi_0|
\leq
|d-g|\varepsilon Q_{\regD}.
\]

Consequently, the sufficient condition

\[
\boxed{
|\Deltapi_0|>|d-g|\varepsilon Q_{\regD}
}
\]

guarantees that the same regime remains strictly
preferred.

This result establishes robustness of the regime
comparison at a given fragmentation level under
bounded composition differences and fixed procurement
quantities. It does not establish global monotonicity
when realized quality composition varies with
fragmentation or affects processing technology.

% ============================================================
% REFERENCES
% ============================================================

\end{document}